\documentclass[aps,pra,reprint,floatfix,amsmath,amssymb]{revtex4-2}
\usepackage{graphicx}
\usepackage[colorlinks=true,allcolors=blue]{hyperref}
\newcommand{\D}{\mathcal D}
\newcommand{\Lgen}{\mathcal L}
\newcommand{\dd}{\mathrm d}
\newcommand{\Tr}{\operatorname{Tr}}
\hypersetup{pdfauthor={Yiming Liu and Mingdi Xu}}
\begin{document}
\title{Steady-State Coherence and Condensation under Local Dephasing}
\author{Yiming Liu}
\author{Mingdi Xu}
\email[Contact author: ]{2120230195@mail.nankai.edu.cn}
\affiliation{School of Physics, Nankai University, Tianjin 300071, China}
\date{November 22, 2026}
\begin{abstract}
Local reservoirs can establish spatial coherence while independent number dephasing erases phase information at each site. We derive constraints on every stationary state for finite-range, \(U(1)\)-covariant Lindblad dynamics at fixed positive dephasing rate. In one dimension, correlations of local observables carrying opposite charges obey a power-law upper bound. On a two-dimensional hard-core square lattice of side \(L\), a macroscopic natural occupation requires \(\lambda_j\ge bL/\sqrt{j}\) for \(2\le j\le cL^2\). It also requires an absolutely continuous infrared background in the momentum distribution weighted by the condensate orbital. The exact stationary one-body spectrum of a square-lattice bond pump illustrates how an increasing second occupation at small sizes can accompany a vanishing condensate fraction. In any fixed dimension, macroscopic hard-core occupation requires positive steady-state entropy density, including for local dynamics that break \(U(1)\) covariance.

\end{abstract}
\maketitle

\section{Introduction}

Engineered dissipation can drive a many-body system into a target state~\cite{kraus,verstraete,muller}. In an optical lattice, local number-preserving jumps can align the phases of interacting bosons~\cite{diehl}, and competition with tunneling and interactions can produce dynamical instabilities~\cite{diehlcritical}. The hard-core bond pump that converts a singlet into a zero-magnetization triplet prepares a Dicke state at fixed particle number~\cite{caspar}. At intermediate filling its one-body density matrix has one extensive eigenvalue and a bounded background. We use macroscopic natural occupation in the sense of the density-matrix criteria of Penrose and Onsager and of Yang~\cite{penrose,yangodlro}. Independent number dephasing competes with the alignment at every site.

Equilibrium infrared bounds connect long-wavelength fluctuations to the absence or form of order~\cite{mermin,hohenberg,momoi}. Related results address slow transverse correlations in quantum antiferromagnets~\cite{koma} and depletion in trapped interacting bosons~\cite{fischer}. The Berezinskii--Kosterlitz--Thouless transition gives a distinct setting for algebraic correlations and a finite superfluid response~\cite{kt,nelsonkt}; the weakly interacting two-dimensional gas provides numerical and trapped-gas examples~\cite{prokofev,hadzibabic}. For one-dimensional equilibrium Bose gases, phase fluctuations and their signatures in correlations are reviewed in Ref.~\cite{cazalilla}. Here the state is stationary under a local Markov generator and need not be a Gibbs state.

Driven condensates also have infrared regimes governed by phase fluctuations. Keldysh approaches describe long-distance fluctuations and criticality in open systems~\cite{sieberercritical,maghrebi,siebererreview}. For polariton fluids~\cite{carusottociuti}, phase theories give reduced-dimensional quasicondensation and one-dimensional Kardar--Parisi--Zhang scaling~\cite{chiocchetta,he,squizzato}. In two dimensions the predictions depend on anisotropy, vortices, and the strength of the phase nonlinearity~\cite{altmankpz,wachtel,deligiannis,polaritonregimes}. Experiments have reported Kardar--Parisi--Zhang scaling in one- and two-dimensional polariton condensates~\cite{fontaine,zweidkpz}. Gu, Wang, and Wang derived an effective phase description in a strongly number-conserving spin model~\cite{gu}. Our bounds concern the stationary density matrix of a microscopic number-dephasing model.

Local dissipators can destroy order in spin systems~\cite{hebenstreit}. In dephasing models, interactions and conservation laws can also slow the approach to stationarity~\cite{cai,poletti,polettiglass}. Haga studied on-site number dephasing and bond cooling in a soft-core Bose lattice by mean field and finite-chain spectra~\cite{haga}. For hard-core sites, Caspar \textit{et al.} studied thermal spin flips competing with singlet cooling~\cite{casparthermal}. In a chain with local SWAP measurements and feedback, Hauser \textit{et al.} found numerically that unrecorded on-site \(Z\) measurements give exponentially decaying end-to-end transverse correlations at half filling, with a correlation-length exponent close to \(1/2\)~\cite{hauser}. In a related feedback model, D\"orstel \textit{et al.} obtained an exact massive lattice Green function for the stationary pair fields under fixed-axis dephasing (Appendix~H of Ref.~\cite{doerstel}).

We ask which restrictions survive changes in the local Hamiltonian and dissipative terms, including changes that break translation invariance. The one-dimensional bound applies to all stationary states with the stated microscopic locality and noise assumptions. In two dimensions the ordering of the natural occupations and the location of the diffuse spectral weight answer distinct questions. The first can be read from the eigenvalues of the one-body matrix alone. The second requires the spatial profile of the leading orbital.

\section{Dynamics and observables}
We use the Gorini--Kossakowski--Lindblad--Sudarshan form of a Markov generator~\cite{gorini,lindblad}; Ref.~\cite{daley} reviews related trajectory methods for open many-body systems. We consider an autonomous generator
\begin{equation}
 \Lgen=\mathcal K+\gamma\sum_x\D[n_x],\qquad
 \D[A]\rho=A\rho A^\dagger-\tfrac12\{A^\dagger A,\rho\}.
 \label{eq:model}
\end{equation}
Each site has bounded local dimension and a bounded on-site charge \(n_x\). Write \(\mathcal K=\sum_X\mathcal K_X\), with local GKLS terms of uniformly bounded range and \(J=\sup_x\sum_{X\ni x}\|\mathcal K_X^\dagger\|_{\rm cb}<\infty\). The common dephasing rate \(\gamma>0\) is independent of system size. Additional site-dependent dephasing can be included in \(\mathcal K\). For the spatial bounds we assume global \(U(1)\) covariance under rotations generated by \(Q=\sum_x n_x\). Averaging each local term over the global rotation preserves its support, its GKLS form, and the sum, so its adjoint preserves charge on its support. We write \(T_t=e^{t\Lgen^\dagger}\) and use \(\omega\) for any stationary state. Covariance acts on the dynamics and allows one to decompose operator space into charge sectors. Conservation of charge on both sides of the density matrix is a stronger condition, with different consequences for stationary sectors and dissipative transitions~\cite{buca,albert,liuweak}.

\section{Charged correlations in one dimension}
Let \(A_x,B_y\) be unit-norm observables of bounded support separated by a distance \(r\), with opposite charges \(a,-a\), \(a\ne0\). For a chain, a ring, or the infinite chain,
\begin{equation}
 |\omega(A_x B_y)|\le C(1+r)^{-\alpha},\qquad \alpha>0 .
 \label{eq:chain}
\end{equation}
The constants are uniform in system size, position, and stationary state. Single-particle exponential bounds under position dephasing are known~\cite{klausen}. Under suitable mixing assumptions, local dissipative systems exhibit exponential clustering~\cite{kastoryano} and stability under local perturbations~\cite{lucia}. The charged-correlation estimate below uses locality, charge covariance, and independent number dephasing. At finite density, Eq.~\eqref{eq:chain} bounds the absolute row sums of the hard-core one-body matrix \(G_{xy}=\omega(s_x^+s_y^-)\). On \(L\) sites its largest eigenvalue satisfies
\(\lambda_1/L\le [1+2C\sum_{d=1}^L(1+d)^{-\alpha}]/L\to0\), including for spatially inhomogeneous orbitals.

The Hubbard \(\eta\)-pairing operator was introduced by Yang~\cite{yangeta}. In an open Hubbard chain the even on-site pair \(\eta_x^+=(-1)^x c_{x\uparrow}^\dagger c_{x\downarrow}^\dagger\) commutes with the local spin imbalance \(n_{x\uparrow}-n_{x\downarrow}\), allowing the spin-dephasing protocol of Ref.~\cite{tindall} to sustain pair order. The same pair has charge \(a=2\) under \(n_x=n_{x\uparrow}+n_{x\downarrow}\). In that model weak charge dephasing leaves an intermediate time window with enhanced pairing~\cite{tindall}. Dissipation can also sustain nonstationary coherent many-body oscillations in a related Hubbard protocol~\cite{bucaosc}. At any fixed positive rate of independent charge dephasing, Eq.~\eqref{eq:chain} rules out long-range stationary \(\eta\) pairing even with additional local, charge-covariant repair obeying Eq.~\eqref{eq:model}.

To obtain the estimate, isolate the uniform noise mode in a finite interval \(E\) by an orthogonal rotation of the Hermitian jump operators. This mode contributes \(\gamma\D[Q_E]/|E|\), with \(Q_E=\sum_{x\in E}n_x\). On a charge-\(a\) observable it acts as the scalar \(-\gamma a^2/(2|E|)\). The remaining evolution preserves that charge and contracts the operator norm. Use this bound on disjoint intervals around the two supports, doubling their radii from order \(\sqrt r\) to order \(r\) and evolving for time \(uR\) on each scale \(R\). Each step gives a size-independent contraction since \(|E|=O(R)\). For sufficiently small fixed \(u\), the dissipative Lieb--Robinson bound makes the total error exponentially small in \(\sqrt r\)~\cite{poulin,barthel,supp}. The locality estimate extends the finite propagation bound of Hamiltonian spin dynamics~\cite{liebrobinson}. The number of steps grows logarithmically with \(r\). Stationarity then gives Eq.~\eqref{eq:chain}.

\section{Natural occupations in two dimensions}
Let \(s_x^-\) lower a hard-core site, with \(n_x=s_x^+s_x^-\). Define \(G_{xy}=\omega(s_x^+s_y^-)\) on a square of \(V=L^2\) sites, and order its eigenvalues \(\lambda_1\ge\lambda_2\ge\cdots\). We use either the full square torus or the restriction of an infinite stationary state to a square. If \(\lambda_1\ge mV\) for fixed \(m>0\), then
\begin{equation}
 \lambda_j\ge b_m\sqrt{V/j},\qquad
 2\le j\le c_m V .
 \label{eq:ranked}
\end{equation}
The positive constants depend on \(m\), \(\gamma\), and the uniform interaction bounds. The result applies for sufficiently large \(L\). In particular \(\lambda_2\ge cL\). Removing any fixed number \(k\) of orbitals still leaves \(V^{-1}\sum_{j>k}\lambda_j^2\ge c'\log L-O_k(1)\). These occupations can have total weight \(O(V)\), consistent with \(\Tr G\le V\).

The proof uses the stationary variance budget
\begin{equation}
 \omega(Y^2)\ge\gamma\int_0^\tau\dd t\,
           \sum_z|\omega([n_z,T_tY])|^2
 \label{eq:variance}
\end{equation}
for Hermitian \(Y\). It follows by differentiating \(\omega((T_tY)^2)\) and retaining the contributions from the number jumps. Squared-response estimates also occur in classical stochastic dynamics~\cite{katzav}. Here we use a separate phase response at each of many well-separated windows.

Let \(w=\sqrt{\lambda_1}\,v\), with \(v\) a normalized top eigenvector of \(G\). The bound \(ww^\dagger\preceq G\) gives \(|w_x|^2\le G_{xx}\le1\), while \(\sum_x|w_x|^2=\lambda_1\ge mV\). Partition the square into rectangles of side lengths between \(R\) and \(2R\). Those with mean \(|w_x|^2\ge m/2\) cover at least \(mV/2\) sites. Select \(k=\lfloor cV/R^2\rfloor\) of these rectangles, denoted by \(W_i\), at mutual distances of at least \(12R\). Each selection excludes only a bounded number of nearby rectangles. Taking \(c\) small leaves at most \(m^2V/4\) sites in the union of their \(4R\)-enlargements. Denote the complementary sites of the square by \(F_{\rm far}\).

The observable \(A_i=|W_i|^{-1}\sum_{x\in W_i}w_xs_x^-\) probes the orbital in window \(i\). Use the same reference \(B=V^{-1}\sum_{y\in F_{\rm far}}w_ys_y^-\) for all windows. With all sites retained in the reference, its overlap with \(A_i\) equals \((\lambda_1/V)|W_i|^{-1}\sum_{x\in W_i}|w_x|^2\), by \(Gw=\lambda_1w\). The discarded sites change this overlap by at most \(m^2/4\). Consequently \(g_i=\omega(A_i^\dagger B)\) has \(\operatorname{Re}g_i\ge m^2/4\).

For arbitrary complex coefficients \(a_i\), put \(A=\sum_i a_iA_i\) and \(Y=\operatorname{Im}(e^{i\theta}A^\dagger B)\). Let \(Q_i=\sum_{z\in D_i}n_z\), with \(D_i\) the \(R\)-enlargement of \(W_i\). The local rotation generated by \(Q_i\) acts only on \(A_i\) among the windows and the reference. The responses \(d_i(t)=i\omega([Q_i,T_tY])\) therefore satisfy \(d_i(0)=\operatorname{Re}(e^{i\theta}\bar a_i g_i)\). Averaging over \(\theta\) gives a choice for which \(\sum_i|d_i(0)|^2\ge(m^4/32)\sum_i|a_i|^2\).

To control these responses at later times, omit the interactions crossing the boundary of \(D_i\). The resulting evolution commutes with the rotation generated by \(Q_i\). By stationarity the change in \(d_i\) is bounded by the error of this truncation, applied to each term of \(Y\) and its commutator. The Lieb--Robinson bound decays exponentially with the distance from the cut to each endpoint of a two-site term. For a fixed cut, summing over the disjoint windows bounds the row sum of the window-endpoint errors. For a fixed window, summing over the disjoint boundary shells bounds the column sum. Every endpoint is at least \(R-O(1)\) from these shells. Terms from the common reference carry a factor \(1/V\), which absorbs the sum over \(k\le V\) windows. The row and column sums are therefore both \(O((1+R)^p e^{-c'R})\) for \(0\le t\le hR\), with \(h>0\) sufficiently small~\cite{supp}. Their geometric mean bounds the operator norm of the error matrix on coefficient vectors. For large \(R\), this gives \(\sum_i |d_i(t)|^2\ge c_1\sum_i|a_i|^2\), uniformly in \(k\).

Cauchy--Schwarz on each of the disjoint boxes \(D_i\) converts the site sum in Eq.~\eqref{eq:variance} into at least \(\sum_i|d_i(t)|^2/\max_i|D_i|\). Each box has \(O(R^2)\) sites, and the integration time is \(hR\). Hence \(\omega(Y^2)\ge c_2R^{-1}\sum_i|a_i|^2\). Write \(A=\sum_x u_xs_x^-\). Since \(A\) and \(A^\dagger\) commute with the contraction \(B\), one has
\[
 \omega(Y^2)\le\tfrac12\omega(A^\dagger A+AA^\dagger)
 \le u^\dagger Gu+\tfrac12\|u\|_2^2 .
\]
The second inequality uses \(\|[s_x^-,s_x^+]\|=1\). The disjoint window supports give \(\|u\|_2^2\le R^{-2}\sum_i|a_i|^2\), and each window contributes a nonzero orbital vector. Thus \(u^\dagger Gu\ge c_3R\|u\|_2^2\) throughout a \(k\)-dimensional subspace for sufficiently large \(R\). The min--max principle~\cite{bhatia} then gives at least \(\lfloor cV/R^2\rfloor\) occupations exceeding \(c_3R\). Choosing \(R\) proportional to \(\sqrt{V/j}\), with the prefactor small enough that \(k\ge j\), gives Eq.~\eqref{eq:ranked}.

\section{Momentum distributions on a torus}
For any \(|w_x|\le1\), set \(\widehat a(q)=\sum_x e^{-iq\cdot x}w_xs_x^-\), \(N_L(q)=\omega(\widehat a(q)^\dagger\widehat a(q))/V\), and \(m_L=N_L(0)/V\). Choosing \(w_x=e^{-ik\cdot x}\) centers the ordinary momentum distribution, measured in the far-field time-of-flight regime, on \(k\). Lattice-expansion measurements detect coherence across the superfluid--Mott transition~\cite{greiner,blochreview}, and finite expansion times affect their relation to the in-trap momentum distribution~\cite{gerbier}. For a general top natural orbital \(v\), choosing \(w=\sqrt{\lambda_1}\,v\) gives \(m_L=(\lambda_1/V)^2\). This distribution is obtained from \(w_x^*G_{xy}w_y\), by reconstructing \(G\) or applying the orbital's amplitude and phase weights before readout.

Let \(M_L=\max_{q\ne0}N_L(q)\) for the same weights. At fixed \(\gamma>0\) and uniform interaction bounds, the finite-torus estimate~\cite{supp} gives
\begin{equation}
 m_L\le C_\gamma\sqrt{(M_L+1)/L}.
 \label{eq:max-mode}
\end{equation}
The constant \(C_\gamma\) depends on the noise rate and the local interaction bounds. Applying the inequality to an individual sample would require its numerical value. A peak with \(m_L\) bounded away from zero thus needs another mode of occupation at least proportional to \(L\). The window estimate locates one within \(0<|q|\le C L^{-1+\beta}\) for any fixed \(0<\beta<1\)~\cite{supp}. Conversely, bounded occupations at \emph{all} noncentral momenta imply \(m_L=O(L^{-1/2})\). For the natural-orbital weights this gives \(\lambda_1/V=O(L^{-1/4})\).

In a sequence of tori with \(m_L\to m_*>0\), let \(f(q)\dd\ell(q)\) be the absolutely continuous part of any weak limit of \(\mu_L=V^{-1}\sum_q N_L(q)\delta_q\), with \(\dd\ell=\dd^2q/(2\pi)^2\). For each fixed small \(q_0>0\) and large \(H\),
\begin{equation}
 \int_{0<|q|<q_0}\! f(q)\min(H,|q|^{-1})\,\dd\ell
 \ \ge\ c\gamma m_*^2\log H-C_{q_0}.
 \label{eq:infrared}
\end{equation}
Equation~\eqref{eq:infrared} survives removal of all Bragg peaks and singular continuous weight. It excludes a locally square-integrable \(f\), while a sufficiently strong \(1/|q|\) background gives the required logarithm with finite total mass. The proof takes the volume limit at fixed window and filter, removes the singular spectrum, and then sums over window sizes~\cite{supp}. For comparison, Pitaevskii and Stringari developed an equilibrium uncertainty approach~\cite{pitaevskii1991}. The resulting bound \(n(q)\ge n_0/[4S(q)]-1/2\) relates the momentum occupation to the condensate fraction \(n_0\) and static structure factor \(S(q)\)~\cite{pitaevskii}. With \(S(q)\propto |q|\), counting the plane-wave modes in two dimensions yields the same \(L/\sqrt{j}\) scaling. Equations~\eqref{eq:ranked} and \eqref{eq:infrared} obtain their input from the independent number jumps and the finite propagation speed. The ranked bound applies to spatially inhomogeneous orbitals, and the integral bound isolates weight near the condensate after the singular spectrum has been removed.

\section{Stationary one-body spectrum of a square-lattice bond pump}
Consider nearest-neighbor bonds on a periodic square, each with jump \(\sqrt{\kappa}\,|t_0\rangle\langle s|\) from the singlet to the zero-magnetization triplet~\cite{caspar}. On-site number dephasing acts at rate \(\gamma\) as in Eq.~\eqref{eq:model}. At fixed \(0<N<V\) the steady state is unique. The number jumps resolve the occupation configurations, and the bond jumps connect them by nearest-neighbor exchanges~\cite{supp}. The state therefore inherits the symmetries of the square. The diagonal populations obey classical symmetric exclusion. Quantum exclusion models provide a setting in which off-diagonal fluctuations can also be followed~\cite{bernardjin,qfluct}. Here the uniform stationary distribution of the populations fixes the probability of a \(10\) configuration on an ordered bond to \(b=N(V-N)/[V(V-1)]\).

At nonzero separation \(r\), the real correlator \(C(r)=\operatorname{Re}\omega(s_x^+s_{x+r}^-)\) obeys a discrete diffusion equation with decay rate \(\gamma\). The pump sets the contact condition \(C_{\rm aux}(0)+C(e)=2b\), where \(e\) is a nearest-neighbor vector. The physical on-site value is \(N/V\). Define the lattice Green function
\[
 D(q)=\gamma+\kappa(2-\cos q_x-\cos q_y),\quad
 g_L(r)=\frac1V\sum_q\frac{e^{iq\cdot r}}{D(q)} .
\]
Translation invariance diagonalizes the one-body matrix of the unique steady state in a plane-wave basis. Its occupations are~\cite{supp}
\[
 N_L(q)=\frac NV+\frac{2b}{g_L(0)+g_L(e)}
                 \left[\frac1{D(q)}-g_L(0)\right].
\]
The largest occupation is at \(q=0\), and the next largest occurs at the smallest nonzero lattice momentum. At fixed \(\gamma>0\), \(D(q)\ge\gamma\) and \(g_L(0)+g_L(e)\) tends to a positive finite limit. Consequently \(N_L(0)\) stays finite as \(L\) grows.

\begin{figure}[t]
 \centering
 \includegraphics[width=\columnwidth]{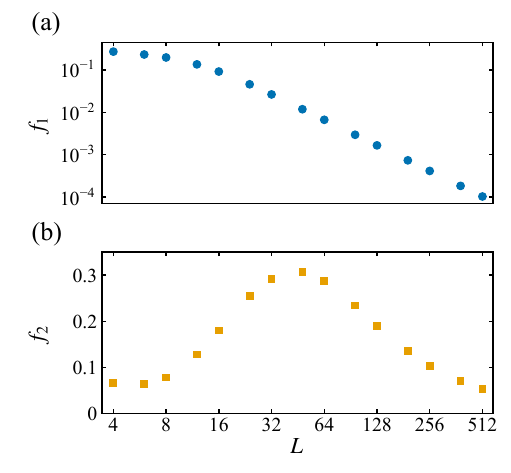}
 \caption{\label{fig:stationary}Stationary natural occupations on the half-filled square torus with nearest-neighbor singlet pumping and \(\gamma/\kappa=0.01\). (a) Condensate fraction \(f_1=\lambda_1/V\). (b) Scaled second occupation \(f_2=\lambda_2/L\). Each point is a finite torus result from the lattice Green function. The same parameters apply at every size. OpenAI Codex (GPT-6.2) assisted in preparing the plotting script.}
\end{figure}

The two trends separate on finite samples. As \(L\) increases from 8 to 32, \(\lambda_2/L\) rises from \(0.0777\) to \(0.2924\). Over the same interval \(\lambda_1/V\) falls from \(0.1955\) to \(0.0264\) [Fig.~\ref{fig:stationary}]. At \(L=128\) the center fraction is \(0.00166\). At \(L=512\) the leading occupation is \(27.22\) particles and \(\lambda_2/L\) has fallen to \(0.0528\). A growing second occupation over a limited range of sizes can therefore accompany a crossover to an uncondensed steady state. The hypothesis of Eq.~\eqref{eq:ranked} requires a positive lower limit of the center fraction for a plane-wave condensate.

\section{Entropy cost of condensation}
The next bound applies to hard-core stationary states in any fixed dimension for Eq.~\eqref{eq:model}. It permits arbitrary bounded local Hamiltonian and dissipative terms and holds without covariance. Let \(\rho_F\) be the state on a finite window of \(V\) sites and set \(u=\sqrt{[(\lambda_1/V)^2-1/V]_+}\), where \([a]_+=\max(a,0)\). For every \(t\ge0\),
\begin{align}
 \frac{S(\rho_F)}{V}
 &\ge \frac{1-e^{-\gamma t}}{2}
       [e^{-\gamma t/2}u-2Jt]_+^2, \label{eq:entropy-time}\\
 \frac{S(\rho_F)}{V}
 &\ge \frac{\gamma u^3}{128(J+\gamma)} .
 \label{eq:entropy}
\end{align}
Here \(S(\rho)=-\Tr(\rho\ln\rho)\). This is the von Neumann entropy of the window. Relative-entropy measures and operational costs of coherence quantify coherence in a chosen basis~\cite{baumgratz,winteryang,streltsov}. The second inequality takes \(t=u/[8(J+\gamma)]\). On a sequence with \(\lambda_1/V\ge m>0\), the entropy density has a positive lower limit of at least \(\gamma m^3/[128(J+\gamma)]\).

Write the site noise as Poisson flips \(Z_x=1-2n_x\) at rate \(\gamma/4\). In the frame that moves all flips to the end of the interval, the remaining terms have the same local norms. The mean of any two-site Hermitian observable of norm at most one changes by at most \(2Jt\) in this frame, for each noise history. To read the flip parity at \(x\), choose the partner \(y\) with largest \(g_x=|G_{xy}|\), \(y\ne x\), and measure the corresponding Hermitian part of \(s_x^+s_y^-\). The independent parity at \(y\) reduces the conditional signal by \(e^{-\gamma t/2}\), leaving a distinguishability controlled by \([e^{-\gamma t/2}g_x-2Jt]_+\).

Independent bits give a lower bound on the entropy of an average quantum encoding via the chain rule for mutual information~\cite{nayak}. Here the bits are physical noise parities and the output is the stationary window. Its entropy bounds the sum of the information about each parity by data processing for quantum relative entropy~\cite{ruskai}. Applying the binary-state relative entropy bound and \(\lambda_1^2\le\Tr G^2\le V+V\sum_xg_x^2\) gives Eq.~\eqref{eq:entropy-time}. The Supplemental Material gives the window argument for a directly infinite stationary state and a finite-block verification~\cite{supp}.

\section{Excluded states and orbital readout}
Consider a common phase \(\theta\), uniform on the circle, and the product \(\rho_\theta^{\otimes V}\) with \(\rho_\theta=[1+p(\cos\theta\,X+\sin\theta\,Y)]/2\). In the phase-averaged state \(G_{xx}=1/2\) and \(G_{xy}=c=p^2/4\) for \(x\ne y\). Its ordinary momentum distribution has \(N_L(0)=1/2+(V-1)c\) and \(N_L(q\ne0)=1/2-c\). For \(0<p<1\) the state is full rank. Its macroscopic peak and flat background violate Eq.~\eqref{eq:max-mode}, and the same natural occupations violate Eq.~\eqref{eq:ranked}. At \(p=1\), phase averaging mixes pure product components and gives only \(O(\ln V)\) entropy, in conflict also with Eq.~\eqref{eq:entropy}. More generally, averaging over the common phase increases the window entropy by at most \(\ln(V+1)\), so a candidate with an entropy area law still has subextensive entropy after averaging.

\begin{figure}[t]
 \centering
 \includegraphics[width=\columnwidth]{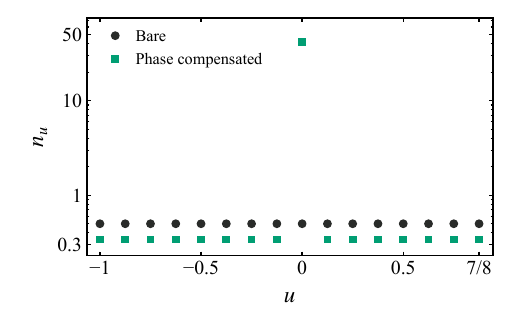}
 \caption{\label{fig:readout}Momentum occupations along \(q_y=0\) for a phase-averaged, full-rank product-state mixture with \(p=0.8\), \(L=16\), and local phase \(\phi_x=2\pi x_1x_2/L\). The axes show \(u=q_x/\pi\) and \(n_u=N_L(\pi u,0)\). The bare occupations equal \(1/2\). Applying \(w_x=e^{-i\phi_x}\) restores \(N_L(0)=41.30\) and \(N_L(q\ne0)=0.34\). Both curves use unit-modulus weights. Using \(w=\sqrt{\lambda_1}\,v\) multiplies the compensated occupations by \(\lambda_1/V\). OpenAI Codex (GPT-6.2) assisted in preparing the plotting script.}
\end{figure}

A local phase pattern can hide this peak in an ordinary momentum image while preserving every natural occupation. In each product component rotate the state by \(\prod_x e^{i\phi_xn_x}\), with \(\phi_x=2\pi x_1x_2/L\), so that \(\langle s^-_x\rangle\) acquires the factor \(e^{i\phi_x}\). The Fourier transform of \(e^{i\phi_x}\) has constant modulus on the torus, so the bare distribution is flat. Removing the known phase before Fourier transformation recovers the peak and its bounded background [Fig.~\ref{fig:readout}].

\section{Discussion}
Diagonal subalgebras and sectors with a fixed number of occupation mismatches occur in solvable models~\cite{foss,essler,doerstel}. Exact dephasing benchmarks include a diffusive open spin chain and the spectrum of a tight-binding chain~\cite{znidaric,medvedyeva}. Finite-range one-dimensional quadratic models can exhibit exponentially decaying Green functions~\cite{quadratic}. In interacting qubits with Heisenberg XXZ couplings, matched local gain-to-loss ratios can give a correlation-free stationary state~\cite{nogoqubits}. For hard-core terms on at most two sites that conserve number on their support, diagonality of each full density drift \(\Lgen^\dagger n_x\) gives exponential decay even in stationary states with a particle current~\cite{supp}. For example, the chain with bond jump \(\sqrt\kappa\,|t_0\rangle\langle s|\) from singlet to triplet has inverse correlation length \(\xi^{-1}=\operatorname{arcosh}(1+\gamma/\kappa)\) in lattice units~\cite{supp}. At intermediate filling and weak noise, chains shorter than \(\xi\sim\sqrt{\kappa/(2\gamma)}\) can retain appreciable coherence. Entropy production for quantum dynamical semigroups has been studied in terms of entropy change and relative-entropy decay~\cite{spohn,selfnoise}. For a specified jump representation with an extensive reverse-product budget, condensation also requires an extensive stationary repair-jump rate~\cite{das,supp}.

For a fixed noise strength the square-lattice example gives a practical reason to follow both \(\lambda_1/V\) and the peak-excluded spectrum across sizes. A finite-resolution momentum image combines contributions that the infinite-volume measure separates. For a spatially inhomogeneous condensate all modes in the comparison must use the same orbital weights. Two-dimensional quasi-long-range order with a subextensive \(\lambda_1\) falls outside the positive-fraction premise of Eq.~\eqref{eq:ranked}.

Whether general finite-range dynamics can sustain a two-dimensional condensate at fixed number dephasing remains open. Such a stationary state would have to support an entire tail of large natural occupations, diffuse weight in the orbital-weighted spectrum, and positive entropy density.

\paragraph{Data Availability.}
The accompanying data and code archive contains the finite-size occupations for Fig.~\ref{fig:stationary}, the full momentum grid for Fig.~\ref{fig:readout}, and the scripts and output for the finite-matrix checks.

\paragraph{AI Use Disclosure.}
OpenAI Codex (GPT-6.2) assisted with working through analytical derivations, organizing and checking references, preparing Python scripts for finite-system numerical checks and figures, and drafting and revising the manuscript.
The authors take responsibility for the scientific content and the final manuscript.
% Before submission, add the authors' confirmed direction and verification details. See the bilingual draft.

\bibliography{references}
\end{document}

\setcounter{secnumdepth}{2}
\title{Supplemental Material for Steady-State Coherence and Condensation under Local Dephasing}
\author{Yiming Liu}
\author{Mingdi Xu}
\email[Contact author: ]{2120230195@mail.nankai.edu.cn}
\affiliation{School of Physics, Nankai University, Tianjin 300071, China}
\date{November 22, 2026}
\maketitle

\section{Stationarity, truncation, and the one-dimensional bound}

We use \(\D[J](\rho)=J\rho J^\dagger-\{J^\dagger J,\rho\}/2\).
For a finite set \(E\), the restricted generator \(\Lgen_E\) retains the terms entirely supported in \(E\). Use the \(U(1)\)-averaged local decomposition in the main article, so each term is covariant on its support. On \(E\), complete the uniform vector \((1,\ldots,1)/\sqrt{|E|}\) to a real orthonormal basis \((v^0,v^1,\ldots)\). The transformed jumps \(N_j=\sum_{x\in E}v_x^j n_x\) satisfy \(\sum_j\D[N_j]=\sum_{x\in E}\D[n_x]\). With \(Q_E=\sum_{x\in E}n_x\) this gives
\begin{equation}
 \Lgen_E=\mathcal M_E+\frac{\gamma}{|E|}\D[Q_E].
 \label{sm:split}
\end{equation}
Here \(\mathcal M_E\) is a GKLS generator covariant under \(Q_E\). Since \(\D[Q_E]^\dagger=-[Q_E,[Q_E,\cdot]]/2\), its restriction to charge \(a\) is scalar. If \(X\) is an operator of this charge on \(E\), then
\begin{equation}
 \|e^{t\Lgen_E^\dagger}X\|\le e^{-\gamma a^2t/(2|E|)}\|X\|.
 \label{sm:1d-con}
\end{equation}
The residual semigroup generated by \(\mathcal M_E^\dagger\) is unital and completely positive and contracts the operator norm for complex operators.

Work on a chain or ring with the endpoints a distance \(r\) apart. Let \(R_0=\lceil\sqrt r\rceil\), \(R_j=2^jR_0\), and \(J=\max\{j:R_j\le r/4\}\) for sufficiently large \(r\). Let \(E_j^\pm\) be the radius-\(R_j\) neighborhoods of the two supports and \(E_j=E_j^+\cup E_j^-\). For bounded endpoint supports, \(|E_j^\pm|\le bR_j\) with a fixed \(b\). The neighborhoods in \(E_j\) are farther apart than the interaction range. Put \(t_j=uR_j\), \(F_{-1}=A_xB_y\), and \(F_j=e^{t_j\Lgen_{E_j}^\dagger}F_{j-1}\). Each \(F_j\) is a product of two operators of charges \(a,-a\). The charges are inherited on enlargement since the added sites carry identity factors. Equation~\eqref{sm:1d-con} gives \(\|F_j\|\le e^{-\gamma a^2u/b}\|F_{j-1}\|\).

A finite-range dissipative Lieb--Robinson bound~\cite{barthel} compares evolutions that differ only outside the relevant neighborhoods. The support of \(F_{j-1}\) has a buffer of width at least \(R_j/2-O(1)\) from the omitted terms. For constants \(C,p,v,\nu>0\) independent of size,
\begin{equation}
 \|(T_{t_j}-e^{t_j\Lgen_{E_j}^\dagger})F_{j-1}\|
 \le C(1+R_j)^p e^{vt_j-\nu R_j/2}\|F_{j-1}\| .
 \label{sm:lr-1d}
\end{equation}
At open ends the estimate uses the cuts that lie inside the chain. Choose \(vu<\nu/4\). The difference between \(T_{\sum_j t_j}(A_xB_y)\) and \(F_J\) is at most the sum of the errors in Eq.~\eqref{sm:lr-1d} by the contraction of each unrestricted \(T_t\). This sum is \(O(e^{-c\sqrt r})\). As \(J+1\ge \log_2(r/4R_0)\), the norm of \(F_J\) is bounded by \(C r^{-\gamma a^2u/(2b\log2)}\). Stationarity gives the same upper bound on \(|\omega(A_xB_y)|\), with a larger \(C\) to include short separations. The argument uses finite times and bounded regions for each fixed \(r\), and applies directly to a stationary state of the infinite-chain quasilocal dynamics.

For use below, the exact GKLS identity on a finite volume is
\begin{equation}
 \Lgen^\dagger(X^\dagger X)-(\Lgen^\dagger X)^\dagger X-X^\dagger\Lgen^\dagger X
   =\sum_j[J_j,X]^\dagger[J_j,X],
 \label{sm:identity}
\end{equation}
where \(J_j\) includes all jumps. Apply this to \(X=T_tY\). The expectation of the first term vanishes in a stationary state, which yields
\begin{equation}
 \omega(Y^\dagger Y)\ge
 \gamma\int_0^T \sum_z|\omega([n_z,T_tY])|^2\,\dd t
 \label{sm:budget}
\end{equation}
by integration, retention of the number jumps, and positivity of the variance of each commutator. Classical response bounds with additive noise use an analogous squared response~\cite{katzav}.

\section{The ranked natural occupations}
\label{sm:ranked}

Fix \(m>0\) with \(\lambda_1\ge mV\), and set \(m_F=\lambda_1/V\).
For a normalized top eigenvector \(v\), let \(w=\sqrt{\lambda_1}v\). Positivity implies \(G\succeq ww^\dagger\), hence \(|w_x|\le1\) and \(\sum_x |w_x|^2=m_F V\).
Partition the square into rectangles with sides between \(R\) and \(2R\). Those on which the mean of \(|w_x|^2\) is at least \(m/2\) cover at least \(mV/2\) sites and hence number at least \(mV/(8R^2)\).
Greedily select rectangles separated by distance at least \(12R\), deleting a bounded number of candidates at each step. For \(R_0\le R\le aL\) we can select \(k=\lfloor cV/R^2\rfloor\ge2\) such windows \(W_i\). Choose \(c\) small enough that their \(4R\)-enlargements remove at most \(m^2V/4\) sites, and \(a\) small enough that \(k\ge2\) throughout the range. Write \(F_{\rm far}\) for the remaining sites. Let \(D_i\) be the \(R\)-enlargement of \(W_i\) and \(Q_i=\sum_{z\in D_i}n_z\). The \(D_i\) are disjoint.

Define
\begin{align}
 A_i&=|W_i|^{-1}\sum_{x\in W_i}w_xs_x^-,
 &B_0&=V^{-1}\sum_x w_xs_x^-,
 &B&=V^{-1}\sum_{x\in F_{\rm far}}w_xs_x^- .
\end{align}
All three norms are at most one. The eigenvalue equation gives
\(\omega(A_i^\dagger B_0)=m_F |W_i|^{-1}\sum_{x\in W_i}|w_x|^2\ge m^2/2\).
Since \(\|B-B_0\|\le m^2/4\), \(g_i=\omega(A_i^\dagger B)\) has real part at least \(g_*=m^2/4\).

Take any coefficients \(a=(a_i)_{i=1}^k\), let \(A=\sum_i a_i A_i\), and use \(Y=\operatorname{Im}(e^{i\theta}A^\dagger B)\). The response \(d_i(t)=i\omega([Q_i,T_tY])\) obeys
\begin{align}
 d_i(0)&=\operatorname{Re}\bigl(e^{i\theta}\bar a_i g_i\bigr),\\
 \sum_i |d_i(0)|^2 &\ge \tfrac12 g_*^2\|a\|_2^2
 \qquad \text{for some }\theta .
 \label{sm:joint-phase}
\end{align}
The second line follows by averaging over \(\theta\).

To bound the change in response, let \(T_t^{(i)}\) omit all terms crossing \(\partial D_i\). Its covariance under \(Q_i\) and stationarity for \(T_t\) give
\begin{equation}
 \frac{d_i(t)-d_i(0)}{i}
 =\omega\bigl([Q_i,(T_t-T_t^{(i)})Y]\bigr)
   +\omega\bigl((T_t^{(i)}-T_t)[Q_i,Y]\bigr) .
 \label{sm:response-error}
\end{equation}
The second term only contains the \(i\)th window term in \(Y\). Let \(S_i\) be the range-thick shell of cut sites, and \(\alpha_{jx}=|w_x|{\bf1}_{x\in W_j}/|W_j|\). The truncated evolution error on a two-site term at \(x,y\) is at most \(C e^{v_{\rm LR}t}\sum_{z\in S_i}[e^{-\mu d(z,x)}+e^{-\mu d(z,y)}]\) by the dissipative Lieb--Robinson bound~\cite{barthel}. After summing the coefficients and using \(\|Q_i\|\le CR^2\), the first term of Eq.~\eqref{sm:response-error} is bounded componentwise by \(C(1+R)^p e^{v_{\rm LR}t}M|a|\), with
\begin{equation}
 M_{ij}=\sum_{z\in S_i}\sum_x \alpha_{jx}e^{-\mu d(z,x)}
             +\frac1V\sum_{z\in S_i}\sum_{y\in F_{\rm far}}e^{-\mu d(z,y)}.
\end{equation}
The same estimate with the diagonal of \(M\) bounds the second term. All windows and the far reference are separated from every shell by \(R-O(1)\). For the first part of \(M\), the row sum uses \(\sum_j\alpha_{jx}\le1\) and the exponential spatial tail. The column sum uses disjoint \(S_i\) and \(\sum_x\alpha_{jx}\le1\). Both are \(O((1+R)^{p'}e^{-c'R})\). The second part has entries bounded by the same quantity divided by \(V\), and \(k\le V\). The Schur bound, namely the geometric mean of the maximal row and column sums, therefore gives
\begin{equation}
 \|d(t)-d(0)\|_2\le C(1+R)^s e^{-c''R}\|a\|_2,\qquad 0\le t\le hR
\end{equation}
for sufficiently small \(h>0\). This estimate is uniform in \(k\).

For \(R_0\) large, Eqs.~\eqref{sm:budget} and \eqref{sm:joint-phase}, and Cauchy--Schwarz on the disjoint \(D_i\), give
\begin{equation}
 \omega(Y^2)\ge\frac{\gamma}{CR^2}\int_0^{hR}\sum_i |d_i(t)|^2\,\dd t
 \ge c_0 R^{-1}\|a\|_2^2 .
\end{equation}
Let \(d_x^{\,A}=\sum_i a_i w_x{\bf1}_{x\in W_i}/|W_i|\).
Since \(B\) commutes with \(A,A^\dagger\) and has norm at most one,
\begin{align}
 \omega(Y^2)&\le \tfrac12\omega(A^\dagger A+AA^\dagger)\\
 &\le (d^{\,A})^\dagger Gd^{\,A}+\tfrac12\|d^{\,A}\|_2^2 .
\end{align}
The last step uses the one-site commutator of the hard-core lowering and raising operators, of norm one. The disjoint windows give \(\|d^{\,A}\|_2^2\le R^{-2}\|a\|_2^2\). Raising \(R_0\) if necessary yields \((d^{\,A})^\dagger Gd^{\,A}\ge (c_0/2)R\|d^{\,A}\|_2^2\). The vectors \(d^{\,A}\) span a \(k\)-dimensional space, since each window contains a nonzero component of \(w\). Courant--Fischer gives at least \(k\) eigenvalues above \((c_0/2)R\). Choose \(R\) as the integer part of \(\min(aL,\sqrt{cV/(2j)})\) for \(2\le j\le c_m V\), reducing \(c_m\) to ensure \(R\ge R_0\). This gives the ranked bound. Summing \(V^{-1}\lambda_j^2\) over this range after fixed \(k\) yields the logarithmic lower bound in the main article.

For a square cut out of an infinite stationary state, the \(D_i\) may extend past its boundary. The far reference and \(w\) stay inside the square, while all cuts and time evolutions are made on the full lattice. The shell estimates are uniform in the surrounding volume. To obtain Eq.~\eqref{sm:budget}, first integrate the finite-box operator identity~\eqref{sm:identity}, retaining the number jumps on \(D=\bigcup_iD_i\). For the finite-box evolution \(T^\Lambda\) this gives
\[
 T^\Lambda_\tau(Y^\dagger Y)-(T^\Lambda_\tau Y)^\dagger T^\Lambda_\tau Y
 \ \ge\ \gamma\int_0^\tau T^\Lambda_{\tau-t}
 \left(\sum_{z\in D}[n_z,T^\Lambda_tY]^\dagger[n_z,T^\Lambda_tY]\right)\dd t .
\]
At fixed \(\tau\) and fixed square, \(D\) is finite. Lieb--Robinson convergence gives the same inequality for the infinite evolution. Taking the infinite stationary expectation, using stationarity for \(T_{\tau-t}\) and the positivity of each commutator variance, yields the required budget.

\section{Positive entropy density}
\label{sm:entropy}

For hard-core sites set \(Z_x=1-2n_x\), so \(\gamma\D[n_x]=(\gamma/4)(\operatorname{Ad}_{Z_x}-1)\).
The independent site clocks have rate \(\gamma/4\). In an interval of length \(t\), let \(B_x\) denote the flip parity, with \(p=\Pr(B_x=1)=(1-e^{-\gamma t/2})/2\). Keep the full flip sequence initially fixed. Move every flip to the end using the rotating frame defined by the product of the flips up to time \(s\). Between flips the rotated generator \(\widetilde{\mathcal K}_s\) consists of the same local terms conjugated by products of on-site unitaries. This preserves supports and completely bounded norms. For a Hermitian \(O\) supported on \(x,y\) and of norm at most one, the rotated propagator obeys
\begin{equation}
 \|\widetilde T_{t,0}O-O\|
 \le\int_0^t\|\widetilde T_{s,0}\widetilde{\mathcal K}_s^\dagger O\|\,\dd s
 \le 2Jt .
 \label{sm:entropy-local}
\end{equation}
The estimate uses contractivity and the facts that only terms intersecting \(x,y\) act on \(O\) and that their norms sum to at most \(2J\).

Choose \(y\ne x\) to maximize \(g_x=|G_{xy}|\) in the window \(F\), with \(g_x=0\) when there is no partner. For \(g_x>0\) read the Hermitian part \(O=\operatorname{Re}(e^{-i\arg G_{xy}}s_x^+s_y^-)\). It has mean \(g_x\) in the starting stationary state, and the final flips multiply it by \((-1)^{B_x+B_y}\). Conditional on \(B_x=a\), averaging over the other clocks gives an expectation within \(2Jt\) of \((-1)^a e^{-\gamma t/2}g_x\). Hence the two conditional window states \(\sigma_0,\sigma_1\) satisfy
\begin{equation}
 \|\sigma_0-\sigma_1\|_1\ge 2[e^{-\gamma t/2}g_x-2Jt]_+ .
\end{equation}
The result for \(g_x=0\) follows by nonnegativity. Let \(\bar\sigma=(1-p)\sigma_0+p\sigma_1=\rho_F\). The mutual information between the parity and the output is the average relative entropy to \(\bar\sigma\). Quantum Pinsker with natural logarithms gives
\begin{equation}
 I(B_x:F)\ge \tfrac12 p(1-p)\|\sigma_0-\sigma_1\|_1^2
 \ge 2p(1-p)[e^{-\gamma t/2}g_x-2Jt]_+^2 .
\end{equation}

In the classical--quantum state that retains all window parities, the chain rule and independence give
\begin{equation}
 S(\rho_F)\ge I(B_F:F)=\sum_x I(B_x:F B_{<x})\ge \sum_x I(B_x:F) .
 \label{sm:entropy-sum}
\end{equation}
The first inequality subtracts the nonnegative average entropy of the conditional states, and the last uses data processing. This is the same information inequality used in random access coding~\cite{nayak}. The dynamical part is Eq.~\eqref{sm:entropy-local}, which connects the parity distinguishability to the condensate and the microscopic strength. The events need not be monitored. The operators for different partners need not be measured simultaneously.

Since \(\lambda_1^2\le\Tr G^2\le V+V\sum_xg_x^2\), \(\|g\|_2\ge\sqrt V\,u\), with \(u\) as in the main article. More generally, \(\|(a g-b)_+\|_2\ge(a\|g\|_2-b\sqrt V)_+\) for \(a,b\ge0\). Using \(2p(1-p)=(1-e^{-\gamma t})/2\) in Eq.~\eqref{sm:entropy-sum} gives the finite-time inequality. With \(t=u/[8(J+\gamma)]\) we have \(\gamma t\le 1/8\), \(1-e^{-\gamma t}\ge \gamma t/2\), and \(e^{-\gamma t/2}u-2Jt\ge u/2\). Substitution gives the coefficient \(1/128\).

For an infinite stationary state, start from its marginal on an increasing auxiliary box and retain the clock labels on the fixed window \(F\). Conditional on the clocks in \(F\), average the exterior clocks into the generator. The conditional local evolution converges for each fixed time by the Lieb--Robinson bound, whose constants are uniform under those site rotations. The marginal conditioned on each of the finitely many window parity strings therefore converges. The unconditional output is the stationary marginal. Continuity of the finite-window entropy and mutual information gives Eq.~\eqref{sm:entropy-sum} for the directly infinite state.

A common \(U(1)\) phase average preserves \(G_F\). It is equivalent on the window to a mixture of \(V+1\) discrete charge rotations, so it changes the entropy by at most \(\ln(V+1)\). For the common-phase product mixtures considered in the main article, the input entropy density is the binary entropy \(h_2((1+p)/2)\), with \(h_2(q)=-q\ln q-(1-q)\ln(1-q)\). The phase average places the output entropy density between that value and that value plus \(\ln(V+1)/V\). At \(p=1\), the charge sectors each contain a single normalized Dicke component of the input, with weight \(2^{-V}\binom VN\) in sector \(N\). The nonzero eigenvalues of the averaged state are precisely these weights.

For a low-entropy candidate \(\sigma_F\) with \(S(\sigma_F)/V\to0\) and \(\lambda_1(G_{\sigma_F})/V\ge m>0\), the same bound gives a nonzero separation from any stationary \(\rho_F\) in full-window trace distance. With \(\delta_F=\|\sigma_F-\rho_F\|_1/2\), a normalized orbital \(v\) has \(0\le B_v^\dagger B_v/V\le1\) for \(B_v=\sum_x v_xs_x^-\). The stationary condensate fraction is at least \(m-\delta_F\). The finite-dimensional entropy continuity bound gives \(S(\rho_F)/V\le S(\sigma_F)/V+\delta_F\ln2+h_2(\delta_F)/V\). Taking a subsequence approaching \(\liminf\delta_F\) and using the condensate threshold \(m/2\) if this limit is below \(m/2\) yields
\begin{equation}
 \liminf_F\delta_F\ge
 \min\!\left\{\frac m2,\frac{\gamma m^3}{1024(J+\gamma)\ln 2}\right\}.
\end{equation}

\section{Two windows and the finite-volume spectral inequality}
\label{sm:windows}

On a square torus take \(a_x=w_xs_x^-\), \(|w_x|\le1\), and the measure \(\mu_L\) of the main article. Let \(u_R\ge0\) be a fixed smooth bump rescaled to radius \(R\), sampled on the lattice and divided by its sum. Thus \(\|u_R\|_1=1\), \(\|u_R\|_2^2\le C/R^2\) and \(|\widehat u_R(q)|\le C_p(1+R|q|)^{-p}\) for all fixed \(p\). The latter follows from repeated discrete differences and monotone comparability of lattice and Euclidean frequency near zero. One can take all windows and buffers in the maximum norm and the displacement \(h_R=6R e_1\), with \(e_1\) a coordinate direction. At a center \(x\), write
\begin{equation}
 A_{1,x}=\sum_z u_R(z)a_{x+z},\qquad
 A_{2,x}=\sum_z u_R(z)a_{x+h_R+z},\qquad A_x=A_{1,x}-A_{2,x}.
\end{equation}
Let \(E_x\) be the radius-\(2R\) box about \(x\). Form \(B_{{\rm far},x}\) by removing the sites within radius \(4R\) of either center from \(B=V^{-1}\sum_z a_z\). This costs at most \(CR^2/V\) in norm, and leaves a buffer of width proportional to \(R\) from both windows and the cut at \(\partial E_x\). For \(R\le L/32\) the boxes and translations fit on the torus.

Set \(Y_x=\operatorname{Im}(A_x^\dagger B_{{\rm far},x})\), where \(\operatorname{Im}Z=(Z-Z^\dagger)/(2i)\). Upon removing terms crossing \(\partial E_x\), the evolution \(\widetilde T_t\) commutes with \([Q_{E_x},\,\cdot\,]\). Before evolution,
\(i[Q_{E_x},Y_x]=\operatorname{Re}(A_{1,x}^\dagger B_{{\rm far},x})\).
For \(t\le uR\) with \(u\) small, the Lieb--Robinson estimate permits both replacements \(T_t\leftrightarrow \widetilde T_t\) on the two sides of this identity, with total expectation error at most \(\epsilon_R=C(1+R)^p e^{-cR}\). To obtain a volume-independent estimate, expand the observables as weighted two-site terms whose total absolute coefficient is bounded. Each term has the stated buffer, so polynomial growth of the cut and \(\|Q_{E_x}\|=O(R^2)\) can be absorbed in \(p\). Stationarity then gives
\begin{equation}
 i\omega_L([Q_{E_x},T_t Y_x])
 =\operatorname{Re}\omega_L(A_{1,x}^\dagger B_{{\rm far},x})+O(\epsilon_R).
 \label{sm:phase}
\end{equation}
The average over \(x\) of the right-hand side is \(m_L+O(R^2/V+\epsilon_R)\) because \(V^{-1}\sum_x A_{1,x}=B\).

Use Cauchy--Schwarz over \(E_x\) in Eq.~\eqref{sm:budget}, followed by Jensen's inequality over \(x\). Since \(uR/|E_x|\ge c/R\),
\begin{equation}
 V^{-1}\sum_x\omega_L(Y_x^2)\ge
 \frac{c\gamma}{R}\left[m_L-CR^2/V-\epsilon_R\right]_+^2.
 \label{sm:windowlow}
\end{equation}
The two windows commute with the far reference and \(\|B_{{\rm far},x}\|\le1\). The operator inequality \((\operatorname{Im} Z)^2\le(Z^\dagger Z+ZZ^\dagger)/2\) gives
\begin{equation}
 \omega_L(Y_x^2)\le\omega_L(A_x^\dagger A_x)+C/R^2.
\end{equation}
Here one uses \(\|[A_x,A_x^\dagger]\|\le \|d_R\|_2^2\) with \(d_R(z)=u_R(z)-u_R(z-h_R)\), since the site commutators have norm at most one and distinct sites commute. Define the Fourier multiplier \(\widehat d_R(q)=\sum_z d_R(z)e^{iq\cdot z}\). Fourier orthogonality under the center average gives \(V^{-1}\sum_x\omega_L(A_x^\dagger A_x)=\int K_R(q)\,\dd\mu_L(q)\), where \(K_R=|\widehat d_R|^2\).

Multiply the resulting bound on \(\int K_R\,\dd\mu_L\) by \(R\) and sum over dyadic \(R\le L/32\). The errors \(R^2/V\), \(\epsilon_R\), and \(R^{-1}\) have bounded dyadic sums. In this sum \([m_L-e]_+^2\ge m_L^2-2m_Le\) for \(e\ge0\) and \(m_L\le1\). The kernel vanishes at zero and the bound
\begin{equation}
 \sum_{R\le H}^{\rm dyadic}RK_R(q)\le C\min(H,|q|^{-1})
 \label{sm:kernel}
\end{equation}
follows by splitting the scales at \(R=1/|q|\), using \(K_R\le C\min(1,R^2|q|^2)(1+R|q|)^{-2p}\). In particular, the finite-volume criterion is \(\int_{q\ne0}\min(L,|q|^{-1})\,\dd\mu_L\ge c\gamma m_L^2\ln L-C\). A weighted sum \(o(\ln L)\) therefore forces \(m_L\to0\) at fixed noise. With \(h_R\) a lattice point nearest \(6Re\) for a real unit vector \(e\), Eq.~\eqref{sm:kernel} strengthens to \(C(\widehat q\cdot e)^2\min(H,|q|^{-1})+C|q|\), by using \(|q\cdot h_R|\le6R|q\cdot e|+C|q|\).

\subsection{Finite-size bound from the off-center occupations}
\label{sm:offcenter}

On the square torus fix any weights \(|w_x|\le1\). Use the same \(a_x=w_xs_x^-\) for the center and every other mode. Define
\[
 N_L(q)=V^{-1}\omega_L(\widehat a(q)^\dagger\widehat a(q)),\qquad
 m_L=N_L(0)/V,\qquad M_L=\max_{q\ne0}N_L(q).
\]
For fixed \(\gamma>0\) and uniform local interaction bounds there is a constant \(C_\gamma\), independent of the weights, stationary state and \(L\), such that for sufficiently large \(L\)
\begin{equation}
 m_L\le C_\gamma\sqrt{\frac{M_L+1}{L}} .
 \label{sm:offcenter-bound}
\end{equation}
This bound also applies to a center occupation fraction that decreases with \(L\).

To see this, use \(R=\lfloor b L\rfloor\) with fixed \(0<b<1/32\). Let \(D\) be the union of the two excluded neighborhoods in the definition of \(B_{{\rm far},0}\), and put \(b_R(z)={\bf1}_{D}(z)/V\). Choose \(b\) small enough that \(|D|/V\le1/2\). As \(B-B_{{\rm far},x}=\sum_z b_R(z)a_{x+z}\), averaging the overlap over all window centers gives
\[
 \frac1V\sum_x\omega_L\!\left[A_{1,x}^\dagger(B-B_{{\rm far},x})\right]
 =\frac1V\sum_q N_L(q)\,\overline{\widehat u_R(q)}\,\widehat b_R(q).
\]
This identity follows by discrete Fourier orthogonality for arbitrary \(G\). The \(q=0\) term is \(m_L|D|/V\). Parseval and Cauchy--Schwarz bound the magnitude of the sum over \(q\ne0\) by \(M_L\|u_R\|_2\|b_R\|_2\le C M_L/V\), since \(\|b_R\|_2=\sqrt{|D|}/V\le CR/V\). The center average of \(\operatorname{Re}\omega_L(A_{1,x}^\dagger B_{{\rm far},x})\) is therefore at least \(m_L/2-C M_L/V\). Applying the variance argument of Eq.~\eqref{sm:windowlow} with this sharper overlap, and using \(K_R(0)=0\), gives
\[
 \frac{c\gamma}{R}
   [m_L/2-CM_L/V-\epsilon_R]_+^2
 \ \le\ \int K_R\,\dd\mu_L+C/R^2
 \ \le\ C(M_L+1)/R^2 .
\]
The last step uses \(V^{-1}\sum_q K_R(q)=\|d_R\|_2^2\le C/R^2\).
Because \(M_L\le V\), \(R\) is proportional to \(L\), and \(\epsilon_R\) is exponentially small at this scale, Eq.~\eqref{sm:offcenter-bound} follows. Thus a uniformly bounded \(M_L\) gives \(N_L(0)/V=O_\gamma(L^{-1/2})\). For the natural-orbital choice \(w=\sqrt{\lambda_1}v\), we have \(m_L=(\lambda_1/V)^2\). Bounded off-center occupations for these weights imply \(\lambda_1/V=O_\gamma(L^{-1/4})\).

For a center fraction \(m_L\ge m_0>0\), one can also locate a large off-center occupation. In Eq.~\eqref{sm:windowlow}, choose \(R\) proportional to \(L\) with \(CR^2/V<m_0/4\). The variance bounds give \(\int K_R\,\dd\mu_L\ge c/L\) at large \(L\). For any fixed \(\beta\in(0,1)\), the part with \(|q|>CL^{-1+\beta}\) contributes \(o(L^{-1})\) by the rapid Fourier decay of \(u_R\) and \(\mu_L(\BZ)\le1\). The remaining part is bounded above by \(\|d_R\|_2^2\max_{0<|q|\le CL^{-1+\beta}}N_L(q)\). Hence this maximum is at least \(c'L\). The result locates a weighted momentum mode in a shrinking disk. Sec.~\ref{sm:ranked} bounds the basis-independent eigenvalues of \(G\).

\subsection{A local phase rotation with a flat bare momentum distribution}
\label{sm:gauge}

An exact change of basis illustrates the role of the weights in an inhomogeneous system. Start with any translation-invariant one-body matrix \(G_{x,x+z}=C(z)\) on a square torus, and conjugate the state by \(U=\prod_x e^{i\theta_x n_x}\), with \(\theta_x=2\pi x_1 x_2/L\). Conjugating the generator by the same unitary preserves its range, local norms, covariance and independent number jumps. For the transformed state,
\[
 G'_{x,x+z}=e^{i(\theta_{x+z}-\theta_x)}C(z),\qquad
 \frac1V\sum_x e^{i(\theta_{x+z}-\theta_x)}
 =e^{2\pi i z_1z_2/L}
 \prod_{j=1}^2\left(\frac1L\sum_{k=0}^{L-1}e^{2\pi i k z_j/L}\right)
 ={\bf1}_{z=0\ {\rm mod}\ L}.
\]
Consequently the bare occupation for \(w_x=1\) equals \(C(0)\) at every lattice momentum. All natural occupations are unchanged by this diagonal unitary similarity of \(G\). Choosing \(w'_x=e^{-i\theta_x}w_x\) recovers the initial weighted matrix \(\bar w_xG_{xy}w_y\) exactly. This example uses only the transformation of an observable and applies also to trial states such as the phase-averaged product family in the main article.

\section{Isolating the absolutely continuous weight}
\label{sm:ac}

For fixed \(R\), let \(k(z)\) have finite support and define \(A'_x=A_x-\sum_z k(z)a_{x+z}\). Use \(Y'_x=\operatorname{Im}[(A'_x)^\dagger B_{{\rm far},x}]\) in Eq.~\eqref{sm:windowlow}. The local commutator bound for a two-site term \(a_i^\dagger a_j\) is
\begin{equation}
 \|[n_y,T_t(a_i^\dagger a_j)]\|\le
   C e^{vt}\bigl(e^{-\nu d(y,i)}+e^{-\nu d(y,j)}\bigr).
\end{equation}
With the reference weights \(1/V\), summing this estimate over \(y\in E_x\) bounds the extra phase-response error by \(C_R(\|k\|_\infty+\|k\|_1/V)\) for \(t\le uR\). The first term uses the summability of \(e^{-\nu d(y,i)}\), and the second uses the same summability at the reference end. Thus
\begin{equation}
 V^{-1}\sum_x\omega_L((Y'_x)^2)\ge
 \frac{c\gamma}{R}\bigl[m_L-CR^2/V-\epsilon_R-
              C_R(\|k\|_\infty+\|k\|_1/V)\bigr]_+^2 .
 \label{sm:modlow}
\end{equation}
The filtered window can overlap with the far reference. In the upper bound for \(\omega_L((Y'_x)^2)\), commute \(B_{{\rm far},x}\) past \(A'_x\) as needed using \(\|[B_{{\rm far},x}^\dagger,A'_x]\|\le(2+\|k\|_1)/V\) and \(\|A'_x\|\le2+\|k\|_1\). The resulting bound after center averaging is
\begin{equation}
 V^{-1}\sum_x\omega_L((Y'_x)^2)
 \le \int|\widehat d_R-\widehat k|^2\,\dd\mu_L
       +\tfrac12(\|d_R\|_2+\|k\|_2)^2+C(2+\|k\|_1)^2/V.
 \label{sm:modup}
\end{equation}

Fix a subsequence with weak limit \(\mu=f\,\dd\ell+\mu_{\rm s}\) and \(m_L\to m>0\). Keep \(R\) and the filter fixed when taking \(L\to\infty\) in Eqs.~\eqref{sm:modlow} and \eqref{sm:modup}. By regularity, there are compact null sets \(K_j\) with \(\mu_{\rm s}(\BZ\setminus K_j)<1/j\) and open \(U_j\supset K_j\) with \(\ell(U_j)<1/j\). Pick smooth \(0\le v_j\le1\) equal to one on \(K_j\) and supported in \(U_j\). Approximate \(\widehat d_R v_j\) uniformly to within \(1/j\) by a trigonometric polynomial \(\widehat k_j\). Its Fourier coefficients obey \(\|k_j\|_\infty\le3/j\) by the \(L^1(\ell)\) bound and \(\|k_j\|_2\le2/\sqrt j+1/j\) by Parseval. Since \(\int_{U_j} f\,\dd\ell\to0\) and the omitted singular mass is small,
\begin{equation}
  \lim_{j\to\infty}\int|\widehat d_R-\widehat k_j|^2\,\dd\mu
      =\int K_R(q)f(q)\,\dd\ell(q).
\end{equation}
Combining the bounds gives \(\int K_R f\,\dd\ell\ge c\gamma m^2/R-C/R^2\). Taking \(j\to\infty\) after the volume limit disposes of the \(\ell^1\) norms of the filters. At this stage singular continuous weight and all atoms have left the spectral integral. Summing the scaled bounds with Eq.~\eqref{sm:kernel} gives the asserted weighted logarithmic lower bound. A fixed outer disk \(|q|<q_0\) suffices because the omitted weight contributes at most \(C/q_0\).

In real space write \(c_{\rm ac}(z)=\int e^{iq\cdot z}f(q)\,\dd\ell(q)\), which tends to zero by Riemann--Lebesgue. The polynomial \(K_R\) has Fourier support \(|z|\le C_0R\), with coefficients bounded by \(C/R^2\) (the autocorrelation of \(d_R\)). Thus \(\sum_{|z|\le C_0 R}|c_{\rm ac}(z)|\ge c\gamma m^2R-C\). The polynomial \(P_H=\sum_{R\le H}^{\rm dyadic}R K_R\) has support \(|z|\le C_0H\), and Eq.~\eqref{sm:kernel} gives \(\|P_H\|_{L^2(\ell)}^2\le C(1+\log H)\). Applying Cauchy--Schwarz to its finite Fourier expansion yields
\begin{equation}
 \sum_{|z|\le C_0H}|c_{\rm ac}(z)|^2\ge c'\gamma^2m^4\log H
\end{equation}
for sufficiently large \(H\). Positivity of both polynomials extends these two Fourier-coefficient bounds to the measure obtained by removing any positive submeasure of \(\mu_{\rm s}\). For the finite torus they also hold in the window \(H,R\le bL\) with \(b\) sufficiently small along sequences with \(m_L\) bounded below, using the measure \(\mu_L-m_L\delta_0\). This follows directly from Eq.~\eqref{sm:windowlow} and the zero value of \(P_H,K_R\) at the origin.

\section{Local phase pulses and angular bounds}

Use the relative-phase observable \(O_x=B^\dagger a_x\). Its response to a pulse generated by \(n_{x+z}\), up to the overall factor \(i\), is
\begin{equation}
 h_L(z,t)=V^{-1}\sum_x\omega_L([n_{x+z},T_tO_x]).
\end{equation}
For fixed \(z\), the functions are equicontinuous on every bounded time interval. Indeed, \(O_x\) is an average of two-site terms with bounded total weight, and the generator acting on each of these terms is uniformly bounded. A further subsequence converges locally uniformly in \(t\) for every \(z\). The commutator bound applied to the two-site terms gives
\begin{equation}
 |h_L(z,t)|\le C e^{vt}(e^{-\nu d(z,0)}+V^{-1}),
 \qquad
 |h(z,t)|\le C e^{vt-\nu |z|}.
\end{equation}
The \(V^{-1}\) term arises from the reference end. Define \(H_t(q)=\sum_z e^{iq\cdot z}h(z,t)\). Then
\begin{equation}
 H_t(0)=-m
 \label{sm:ward}
\end{equation}
for every fixed \(t\). To obtain this identity, remove the reference sites within distance \(3R\) from \(x\), and restrict the dynamics across the boundary of the box of radius \(R\) about \(x\). For the remaining two-site terms, the local rotation in that box commutes with the restricted generator and acts on the bare \(a_x\), with charge \(-1\). Returning to \(T_t\) and using stationarity costs \(C(1+R)^p e^{vt-cR}\). At fixed \(R\) the excluded reference sites cost \(O_R(V^{-1})\) in the rotated expectation. The center average of the untruncated expectation is \(m_L\). First take \(L\to\infty\) and then \(R\to\infty\). The finite-torus sum over \emph{all} \(z\) equals zero by covariance of the neutral \(O_x\). The two limits in Eq.~\eqref{sm:ward} retain the response at fixed distance from the window, while the compensating reference response spreads across the torus.

For finitely supported complex coefficients \(v_z\), take \(P_x=\sum_z v_z a_{x+z}\) and apply Eq.~\eqref{sm:budget} to \(B^\dagger P_x\). The bound \(\|B\|\le1\) gives \(P_x^\dagger BB^\dagger P_x\le P_x^\dagger P_x\). Average over \(x\) and apply Jensen's inequality to obtain
\begin{equation}
 \int\left|\sum_z v_z e^{iq\cdot z}\right|^2\dd\mu_L(q)
 \ \ge\
 \gamma\int_0^T\sum_r \left|\sum_z v_z h_L(r-z,t)\right|^2 \dd t .
\end{equation}
Retain a finite set of \(r\) on the right when taking \(L\to\infty\), then enlarge it to the full lattice. Parseval at finite \(T\) and monotone convergence as \(T\to\infty\) give a measure inequality. Squares of trigonometric polynomials approximate nonnegative continuous functions by uniform approximation of their square roots. Taking the absolutely continuous part of the resulting positive measure yields
\begin{equation}
 f(q)\ \ge\ F(q):=\gamma\int_0^\infty |H_t(q)|^2\,\dd t
 \quad\text{for a.e. }q .
 \label{sm:response}
\end{equation}
Finite-time integrals are continuous, so their increasing limit \(F\) is lower semicontinuous. In particular \(\int_0^\infty\|h(\cdot,t)\|_2^2\dd t\le1/\gamma\). Equation~\eqref{sm:response} has the same response-squared structure as the classical additive-noise inequality in Ref.~\cite{katzav}. Locality and the order of limits in Eq.~\eqref{sm:ward} determine its implications here.

Two pointwise bounds follow by expanding near \(q=0\). Inside a suitably enlarged light cone \(|z|\le v_1(1+t)\), Cauchy--Schwarz gives
\begin{equation}
 |D_p(q,t)|\le C|q|^p(1+t)^{p+1}\|h(\cdot,t)\|_2+C e^{-ct},
 \label{sm:moments}
\end{equation}
where \(D_1=H_t(q)-H_t(0)\) and \(D_2=[H_t(q)+H_t(-q)]/2-H_t(0)\). The two estimates use the first difference of the complex exponential and the second difference of the cosine. The exponential tail accounts for sites outside the enlarged cone. Since \(\|h\|_2^2\) is time integrable, \(\int_0^T (1+t)^{2p+2}\|h\|_2^2\,\dd t=o(T^{2p+2})\). For \(T=A|q|^{-2p/(2p+1)}\) at fixed \(A>0\), Eq.~\eqref{sm:moments} makes the mean squared error on \([0,T]\) tend to zero. Equations~\eqref{sm:ward} and \eqref{sm:response}, with convexity for the average at \(\pm q\), give
\begin{equation}
 |q|^{2/3}F(q)\longrightarrow\infty,\qquad
 |q|^{4/5}\big[F(q)+F(-q)\big]\longrightarrow\infty
\end{equation}
as \(q\to0\). The limits are uniform in direction for the particular lower bound \(F\). The inequality for the spectral density itself is in the almost-everywhere sense.

There is also a bound on every fixed angular sector. Fix a unit direction \(e\), a radius \(0<Q<\pi\), and a resolution \(\delta\). The response is uniformly bounded in real space and has exponentially small absolute sum outside \(|z|\le v_1(1+t)\), so \(\sup_q |H_t(q)|\le C(1+t)^2\). Take a Schwartz function \(\kappa\) whose one-dimensional Fourier transform equals one on \([-2v_1,2v_1]\). The pairing \(\int_{\mathbb R}t\kappa(ts) H_t(se)\dd s\) is \(-m+O(e^{-ct})\) by Eq.~\eqref{sm:ward} and the cone bound. Restricting to \(|s|<Q\) costs \(o(1)\), while \(\|t\kappa(t\cdot)\|_2^2=O(t)\). Thus \(\int_{-Q}^Q |H_t(se)|^2\dd s\ge c m^2/t\).

For one side, let \(N=\lceil K\log(2+t)\rceil\), and approximate the truncated response by its degree-\(N\) Taylor polynomial \(p_t(s)\) on \([0,bN/t]\). The cone bounds and Taylor remainder give uniform error \(O(t^{-2})\) for small \(b\) and large \(K\). At the endpoint \(|p_t(0)|\ge m/2\) for large \(t\). Evaluation at zero on an interval of length \(\ell\) has norm \((N+1)/\sqrt{\ell}\) on degree-\(N\) polynomials in \(L^2\), as follows by summing the endpoint weights of the shifted Legendre polynomials. This gives \(\int_0^Q |H_t(se)|^2\dd s\ge c m^2/[t\log(2+t)]\). Both estimates are uniform in \(e\). On integrating in time up to \(\delta^{-1/6}\), the contribution from \(|s|\le\delta\) is at most \(C\delta(1+\delta^{-1/6})^5=o(1)\). Hence
\begin{align}
 \int_{\delta<|s|<Q}F(se)\,\dd s &\ge c_1\log(1/\delta)-C_Q,\\
 \int_\delta^Q F(se)\,\dd s &\ge c_2\log\log(1/\delta)-C_Q .
\end{align}
Since \(\dd^2q/|q|=\dd s\,\dd\theta\) for positive radial \(s\), a fixed positive-angle sector has at least the second divergence in its weighted \(f\) integral. Combining it with the opposite sector gives the first divergence.

\section{Two-site dynamics with diagonal density drift}

Combine all terms on the same pair \((x,y)\). Local strong number conservation means its Hamiltonian and jump operators commute with \(n_x+n_y\). Applied to \(n_x\), the adjoint pair generator can have off-diagonal components only on the single-particle block, proportional to \(|10\rangle\langle01|\) or its adjoint. Matrix elements between two configurations differing at precisely \(x,y\) isolate that pair in the full drift of \(n_x\). Thus the total diagonality assumption forces the adjoint pair generator to send \(n_x\) to a diagonal observable. The same holds for \(n_y\), and the two-particle projector \(n_xn_y\) and the identity are fixed. The pair generator preserves the span of these four diagonal operators.

In a finite region, consider the span of matrix units of total charge \(+1\) in which the bra and ket occupations differ at exactly one site. When a bond lies outside that site, the input on the bond is diagonal. When it contains the site, the bond input and output have charge \(+1\). For two hard-core sites every such matrix unit differs at precisely one site. Both cases preserve the stated span. Removing the independent noise also preserves it. On this span the adjoint of the removed noise is \(-\gamma/2\) times the identity. Hence the truncated semigroup gives \(\|T_t^E(s_x^+)\|\le e^{-\gamma t/2}\), with the same bound for the charge-\(-1\) span. Take separated balls of radii one quarter of the intersite distance and evolve for a time \(u\,d(x,y)\). Locality gives an exponentially small truncation error when \(u\) is sufficiently small, and the product norm is at most \(e^{-\gamma u d(x,y)}\). Stationarity yields the spatial bound uniformly in volume and stationary state. This argument extends directly to the infinite quasilocal dynamics. Local gain and loss can be included in a weakly \(U(1)\)-covariant version by requiring preservation of the full local diagonal algebra for each pair.

The drift condition allows coherent exchange and dissipative pathways with compensating off-diagonal contributions. On the one-particle block of a bond write \(|l\rangle=|10\rangle\), \(|r\rangle=|01\rangle\), \(|\psi\rangle=a|l\rangle-i b|r\rangle\), where \(a,b>0\) and \(a^2+b^2=1\). Take \(J=\sqrt{\kappa}|l\rangle\langle\psi|\) and \(H=(\kappa ab/2)(|l\rangle\langle r|+|r\rangle\langle l|)\), both zero on the other occupation sectors. The \(lr\) entries of \(\D[J]^\dagger n_x\) and \(i[H,n_x]\) are \(i\kappa ab/2\) and \(-i\kappa ab/2\), respectively. The full pair drift is \(\kappa b^2 n_y(1-n_x)\) at \(x\), with its negative at \(y\).

For an example with a stationary current, apply a channel to every oriented horizontal bond \(x\to y\) at rate \(\Gamma\), with Kraus operators
\begin{align}
 K_0&=\mathbb I-(1-\tau)|10\rangle\langle10|,\\
 K_1&=\sqrt{1-\tau^2}
   \big[\sqrt{1-p}|10\rangle+e^{i\phi}\sqrt p\,|01\rangle\big]\langle10|,
\end{align}
where \(0<\tau,p<1\). Add symmetric SWAP channels on all nearest-neighbor bonds and independent number dephasing. The population process closes on an exclusion process. In a periodic box at fixed occupation \(N\), the uniform distribution on configurations gives a horizontal current per bond
\begin{equation}
 I=\Gamma(1-\tau^2)p\,\frac{N(V-N)}{V(V-1)} .
\end{equation}
The SWAP moves make the diagonal process irreducible in each number sector. A directed update creates a coherent superposition on the bond for a \(10\) input, while \(\Phi^\dagger(s_x^+)=s_x^+[\tau(1-n_y)+n_y]\) on the incoming-site observable of this channel. The occupation-dependent factor illustrates why the proof keeps the larger one-mismatch space.

\subsection{Exact correlation length for singlet-to-triplet pumping}
\label{sm:caspar-ring}

On a ring of \(L\ge4\) hard-core sites, take the nearest-neighbor pump of Ref.~\cite{caspar}, with jump \(\sqrt{\kappa}\,J_{xy}=\sqrt{\kappa}\,|t_0\rangle\langle s|\) on each undirected bond. Here \(|t_0\rangle=(|10\rangle+|01\rangle)/\sqrt2\), \(|s\rangle=(|10\rangle-|01\rangle)/\sqrt2\), and the site noise is \(\gamma\sum_x\D[n_x]\), with both rates positive. At fixed \(0<N<L\) let
\[
 C_r=\frac1L\sum_x\operatorname{Re}\omega(s_x^+s_{x+r}^-),\qquad
 b_L=\frac{N(L-N)}{L(L-1)} .
\]
The diagonal process exchanges \(10\) and \(01\) at rate \(\kappa/4\) on each bond. Its stationary distribution is uniform in the fixed-\(N\) sector, so each of these two bond configurations has probability \(b_L\). Directly on a bond,
\(\D[J_{xy}]^\dagger s_x^+=(s_y^+-s_x^+)/4\) and
\(\D[J_{xy}]^\dagger\operatorname{Re}(s_x^+s_y^-)=|s\rangle\langle s|\).
The translation average of this singlet probability is \(b_L-C_1\). A distinct pair loses coherence at rate \(\gamma\), receiving \(\gamma/2\) from each end. Using these identities in the pair equation gives
\begin{align}
 0&=\tfrac{\kappa}{2}(C_{r+1}+C_{r-1}-2C_r)-\gamma C_r,
       &&2\le r\le L-2, \label{sm:caspar-bulk}\\
 0&=\tfrac{\kappa}{2}(C_2-C_1)+\kappa(b_L-C_1)-\gamma C_1,
       &&r=1. \label{sm:caspar-contact}
\end{align}
Since \(C_{L-r}=C_r\), the second contact equation follows by reflection. The bulk recurrence extends to the contact on setting \(C_0^{\rm aux}=2b_L-C_1\). The physical on-site occupation is \(N/L\).
With \(\vartheta=\operatorname{arcosh}(1+\gamma/\kappa)\), the periodic solution is
\begin{equation}
 C_r=\frac{2b_L\cosh[\vartheta(L/2-r)]}
 {\cosh(\vartheta L/2)+\cosh[\vartheta(L/2-1)]},
 \qquad 1\le r<L .
 \label{sm:caspar-ring-solution}
\end{equation}
At fixed limiting filling in \((0,1)\) the infinite-chain correlation length is \(\xi=1/\vartheta\) in lattice spacings, with \(\xi\sim\sqrt{\kappa/(2\gamma)}\) at weak dephasing.

Summing Eq.~\eqref{sm:caspar-ring-solution} gives the zero-momentum occupation
\[
 N_L(0)=\frac NL+\frac{2b_L}{\sinh\vartheta}
                   \tanh\!\left[\frac{(L-1)\vartheta}{2}\right].
\]
At weak dephasing it approaches \(N/L+b_L(L-1)\) for \(L\ll\xi\) and saturates at fixed filling for \(L\gg\xi\).

\subsection{Stationary momentum distribution on the square torus}
\label{sm:caspar-square}

Put the same jump \(\sqrt{\kappa}\,|t_0\rangle\langle s|\) on every undirected nearest-neighbor bond of an \(L\times L\) square torus, \(L\ge3\), with independent number dephasing of rate \(\gamma>0\). Write \(V=L^2\), \(\nu=N/V\), and \(b=N(V-N)/[V(V-1)]\) for \(0<N<V\). The stationary state in this sector is unique. A stationary density matrix exists in finite dimension. To see that it has full support, take its expectation of the adjoint generator applied to the projector onto its kernel. The Hamiltonian and anticommutator terms vanish, leaving a sum of nonnegative jump contributions. Every jump therefore maps the support into itself. Invariance under the commuting self-adjoint \(n_x\) makes the support the span of a subset of occupation configurations. On a bond with occupations \(10\) or \(01\), the pump has nonzero amplitude to the exchanged configuration. The subset is therefore closed under every allowed nearest-neighbor exchange, and connectedness of the fixed-\(N\) configuration graph gives the entire sector. Finally, if two distinct stationary states \(\rho,\sigma\) existed, subtracting the largest positive multiple of \(\sigma\) that leaves \(\rho-c\sigma\ge0\) would produce a nonzero singular stationary state after normalization. This proves uniqueness. Lattice symmetries then give translation- and point-group-invariant correlations \(C(r)=\omega(s_x^+s_{x+r}^-)\). Inversion and Hermiticity give \(C(r)=C(-r)=\overline{C(r)}\).

Let \({\cal E}=\{\pm e_1,\pm e_2\}\) be the four unit displacements. As on the ring, the symmetric exclusion process fixes every oriented \(10\) probability to \(b\). For \(r\ne0\) a bond touching a single endpoint moves that endpoint to its neighbor with coefficient \(\kappa/4\). If \(r\in{\cal E}\), the bond joining the two endpoints acts only once and contributes \(\kappa(b-C(r))\). After summing over both endpoints, stationarity reads
\begin{align}
 0&=\frac{\kappa}{2}\sum_{\delta\in{\cal E}}
       [C(r+\delta)-C(r)]-\gamma C(r),
       && r\notin\{0\}\cup{\cal E}, \label{sm:square-bulk}\\
 0&=\frac{\kappa}{2}\sum_{\substack{\delta\in{\cal E}\\\delta\ne-e}}
       [C(e+\delta)-C(e)]+\kappa[b-C(e)]-\gamma C(e),
       &&e\in{\cal E}. \label{sm:square-contact}
\end{align}
All four contact values equal \(C(e_1)\). Assigning the auxiliary value \(\widetilde C(0)=2b-C(e_1)\) and taking \(\widetilde C(r)=C(r)\) elsewhere makes the bulk difference equation valid also at contact. Thus \((\gamma-\kappa\Delta/2)\widetilde C\) is supported at the origin, where \(\Delta f(r)=\sum_{\delta\in{\cal E}}[f(r+\delta)-f(r)]\). On the finite torus this operator is invertible. Its Green function is
\begin{equation}
 g_L(r)=\frac1V\sum_q\frac{e^{iq\cdot r}}{D(q)},\qquad
 D(q)=\gamma+\kappa(2-\cos q_1-\cos q_2),
 \qquad q_j=\frac{2\pi n_j}{L},\quad n_j=0,\ldots,L-1 .
 \label{sm:square-green}
\end{equation}
Writing \(\widetilde C=A_L g_L\), the contact condition gives \(A_L=2b/[g_L(0)+g_L(e_1)]\). The denominator is positive because it is the sum of \([1+\cos(q_1)]/[VD(q)]\). Restoring the physical value \(C(0)=\nu\) gives, for the unweighted momentum occupation,
\begin{equation}
 C(r)=A_Lg_L(r)\quad(r\ne0),\qquad
 N_L(q)=\sum_r e^{-iq\cdot r}C(r)
       =\nu+A_L[D(q)^{-1}-g_L(0)] .
 \label{sm:square-occupation}
\end{equation}
The one-body matrix is translation invariant, so these occupations are its eigenvalues. Their maximum occurs at zero momentum. At fixed \(0<\nu<1\) and fixed \(\gamma>0\), the sums for \(g_L(0)\) and \(g_L(e_1)\) converge to finite Brillouin-zone integrals with positive sum. Consequently \(N_L(0)=\nu+A_L[\gamma^{-1}-g_L(0)]\) saturates and \(N_L(0)/V\to0\). At fixed \(L\), sending \(\gamma\downarrow0\) instead gives \(g_L(r)=(\gamma V)^{-1}+O_L(1)\) and \(N_L(0)\to\nu+b(V-1)\).

For a direct finite-sector check we used \(L=3\), \(N=2\), \(\kappa=1\) and \(\gamma=0.1\). The \(\binom{9}{2}=36\) occupation configurations give a Liouvillian of dimension \(1296\); each of the 18 undirected bonds enters once. Solving the trace-normalized stationary equation and diagonalizing \(G\) gives occupations \(1.46904156\) (once), \(0.08863444\) (fourfold), and \(0.04410517\) (fourfold). The largest absolute difference from Eq.~\eqref{sm:square-occupation} over all nine values is below \(10^{-14}\). The maximum absolute matrix element of the stationarity residual is below \(10^{-14}\).

\section{Finite-matrix checks}

OpenAI Codex (GPT-6.2) assisted in preparing the Python scripts used for the finite-matrix checks.

The scripts check the collective-noise split on length-3, 4, and 5 chains with and without loss, at two charges and two times. The maximum generator and evolution errors are \(1.0\times10^{-15}\) and \(4.5\times10^{-16}\). The local pulse check uses two particles on an inhomogeneous \(3\times2\) torus and checks the squared-response bound at all six momenta. The occupation-sum error is below \(10^{-14}\). For the directed channel on the same torus, \(N=2,4\) and \(\phi=0,\pi/3\). The parameters are \(\Gamma=1\), \(\tau=0.55\), \(p=0.65\), the SWAP rate \(0.35\), and \(\gamma=0.5\). The four currents are \(0.1209\) and the maximum steady-state residual is below \(2\times10^{-15}\). For \(N=2\) and \(\phi=\pi/3\), the horizontal coherence is \(0.0233460+0.0188156\,i\).

The finite-ring formula in Eq.~\eqref{sm:caspar-ring-solution} was checked against stationary solutions of the full fixed-number generator for \((L,N)=(4,1),(5,2),(6,2),(6,4)\). The largest absolute difference in the correlations was \(1.4\times10^{-16}\). The Fourier identity for the near reference in Sec.~\ref{sm:offcenter} was also evaluated on fifteen site-dependent, phase-averaged product states with complex weights. Direct spatial averaging and the momentum sum agreed to \(2\times10^{-19}\). Direct diagonalization of \(G\) on three tori reproduced the bare and orbital-weighted occupations used in Sec.~\ref{sm:gauge}.

\section{Actual repair-jump rate}
\label{sm:repair}

In a specified jump representation, take out the Hamiltonian contribution, the on-site number jumps and a unital background. Let \(J_\ell\) be the remaining, possibly nonunital, repair jumps. On a finite stationary state write \(p_\ell=\Tr(\rho J_\ell^\dagger J_\ell)\), \(q_\ell=\Tr(\rho J_\ell J_\ell^\dagger)\), \(P=\sum_\ell p_\ell\) and \(Q=\sum_\ell q_\ell\). Here \(P\) counts actual jumps per unit time in that representation. The entropy extraction at full rank is bounded by
\begin{equation}
 \Tr(\D[J_\ell]\rho\,\ln\rho)
  =\sum_{ab} r_a|(J_\ell)_{ba}|^2\ln(r_b/r_a)
  \le p_\ell\ln(q_\ell/p_\ell),
\end{equation}
where \(r_a\) are eigenvalues of \(\rho\) and the inequality uses Jensen's inequality for \(\ln\). The sum is at most \(P\ln(Q/P)\). The weaker \(Q-P\) follows from \(\ln z\le z-1\), consistent with entropy-rate bounds based on nonunitality~\cite{das}. The Hamiltonian leaves the entropy unchanged and the unital background can only increase it.

At site \(x\), number dephasing increases entropy at rate \((\gamma/4)D(Z_x\rho Z_x\Vert\rho)\). The norm-one observable \(e^{-i\arg G_{xy}}s_x^+s_y^-+\mathrm{H.c.}\) changes sign under \(Z_x\). Its expectation gives \(\|Z_x\rho Z_x-\rho\|_1\ge4|G_{xy}|\); Pinsker therefore gives an entropy production rate at least \(2\gamma g_x^2\). At stationarity,
\begin{equation}
 2\gamma\sum_x g_x^2\le P\ln(Q/P),\qquad
 (\lambda_1/V)^2\le V^{-1}+
       \frac{(P/V)\ln(Q/P)}{2\gamma} .
\end{equation}
For a rank-deficient stationary state, apply the entropy balance to \((1-\epsilon)\rho+\epsilon I/d\) and send \(\epsilon\) to zero at fixed \(V\). The total entropy derivative is \(O(\epsilon|\ln\epsilon|)\), since the generator applied to this state is \(\epsilon\Lgen(I/d)\). A vanishing \(p_\ell\) has a vanishing positive entropy-extraction upper bound since \(p\ln(1/p)\to0\). The right-hand side is incompatible with a negative divergence from any term with positive \(p_\ell\) and vanishing \(q_\ell\). When \(Q=O(V)\), a sequence with \(P=o(V)\) has vanishing condensate fraction. For instance, an active front of length \(O(L)\) with \(P=O(L)\) bounds the two-dimensional condensate fraction by \(O(\sqrt{\log L/L})\). In an infinite stationary state the same density bound follows by evolving a truncated window for a fixed time \(T\), comparing interior marginals using locality and dividing the entropy-balance integral by \(TV\). Boundary errors disappear as the window grows and the bounded entropy stock contributes at most \(\ln 2/T\). This argument assumes the background is locally unital or has a subextensive unitality defect after truncation.

\section{Finite-window entropy checks}

For a three-site system with continuous Hamiltonian and two dissipative bonds, we compare conditional parity blocks with the independent Poisson law. At three times, the largest error among the 24 joint parity probabilities is \(1.11\times10^{-16}\). The mutual-information sum and the individual parity bound are checked on the same states. This test checks the intermediate estimates even when the final spectral lower bound is zero.

For a strictly positive finite-window bound, take a \(4\times4\) block with eight particles. Each pair has a jump \(\sqrt{\kappa}\,|t_0\rangle\langle s|\), where \(|t_0\rangle\) is the zero-magnetization triplet and \(|s\rangle\) is the singlet. Use \(\kappa=4\) and independent site noise \(\gamma=0.4\). Global exchange symmetry reduces a real stationary density matrix to entries \(f_r\) indexed by half the Hamming distance \(r\) between two configurations. Enumerating pair terms gives
\(\dot f_r=\kappa r^2 f_{r-1}-(\kappa r^2+\gamma r)f_r\) for \(1\le r\le8\), with \(f_0=\binom{16}{8}^{-1}\). Thus \(f_r/f_{r-1}=r/(r+\gamma/\kappa)\). Diagonalization in the Johnson scheme gives \(\lambda_1(G)=4.136363636\) and \(S(\rho_F)/V=0.1004509\). The trace is unity and the purity computed from this spectrum agrees with the sum of squared matrix entries. With the norm bound \(J\le2\kappa(16-1)=120\), the finite-window lower bound is \(7.41\times10^{-9}\). The block is a finite test. A lattice of uncoupled copies of such blocks has bounded natural occupations.

\bibliography{references}